\documentclass[10pt,twocolumn]{article}

\usepackage[letterpaper,margin=0.72in]{geometry}
\usepackage[T1]{fontenc}
\usepackage[utf8]{inputenc}
\usepackage{lmodern}
\usepackage{microtype}
\usepackage{graphicx}
\usepackage{booktabs}
\usepackage{amsmath,amssymb}
\usepackage{natbib}
\usepackage{url}
\usepackage[hidelinks]{hyperref}

\graphicspath{{figures/}}
\title{\bfseries Residual-Misprediction-Driven Agent Search for Fixed-Budget Branch Predictors}
\author{Guolin Yang}
\date{}

\begin{document}
\maketitle

\begin{abstract}
Improving conditional branch predictors has traditionally followed a manual loop: inspect residual mispredictions, propose one structural or update-policy change, and validate it in simulation. The 2025 Championship Branch Prediction (CBP2025) fixed the storage budget at 192~KB; submissions were designed and tuned on 105 public training traces and ranked on traces released after the competition. We present an iterative optimization workflow executed by a supervisor agent and worker agents. The workflow profiles residual errors, prices storage changes, proposes one modification at a time, and freezes a held-out acceptance rule before each decision. Applied to all nine CBP2025 submissions, it produced a rule-passing improvement for every host. On the winning RUNLTS submission, MPKI decreased from 3.1975 to 3.1864 using 2,028 additional bits. The promoted configurations improved over their shipped versions across the ten evaluated hosts on the official 568-trace evaluation set. The resulting RUNLTS-derived predictor is the best-known branch predictor under this benchmark and budget.
\end{abstract}

\section{Introduction}

Hardware conditional branch predictors infer whether an upcoming conditional branch will be taken before the branch executes. Human design of these predictors typically starts by locating residual mispredictions, asking what information is available at prediction time, and measuring a structural or update-policy change in a common simulator. Submissions to the Championship Branch Prediction (CBP) competitions have largely followed this pattern: each new structure or policy targets a class of observed residual errors. CBP2025 fixed the storage budget at 192~KB and used mispredictions per kilo-instruction (MPKI) as its primary metric \citep{koizumi2025runlts,seznec2025tage}. At this budget, simply adding capacity has diminishing returns; remaining errors are more often determined by predictor structure and update policy than by a lack of storage \citep{seznec2025tage}.

This loop is effective, but it tests one hypothesis at a time and relies on the same 105 public traces for design and tuning. All nine CBP2025 submissions were developed on those traces. The organizers then used traces released only after the competition to determine the final ranking, in part to expose specialization to the public training set \citep{koizumi2025runlts,seznec2025tage}.

Recent work has increasingly used agents to generate hardware-design candidates and to filter them with compilation or simulation results. These studies show that a generator need not be correct on its first attempt if the evaluator is reliable. However, the object being modified is usually the candidate itself: the task, design space, and optimization objective are specified by a researcher before the loop begins \citep{romera2024mathematical,novikov2025alphaevolve,blasberg2026agentic,wang2026agentdse,fu2025gem5}. When the public set is small and the same traces are used for search and scoring, a reported gain can hold on that set without transferring to new traces.

\begin{figure}[t]
  \centering
  \includegraphics[width=\columnwidth]{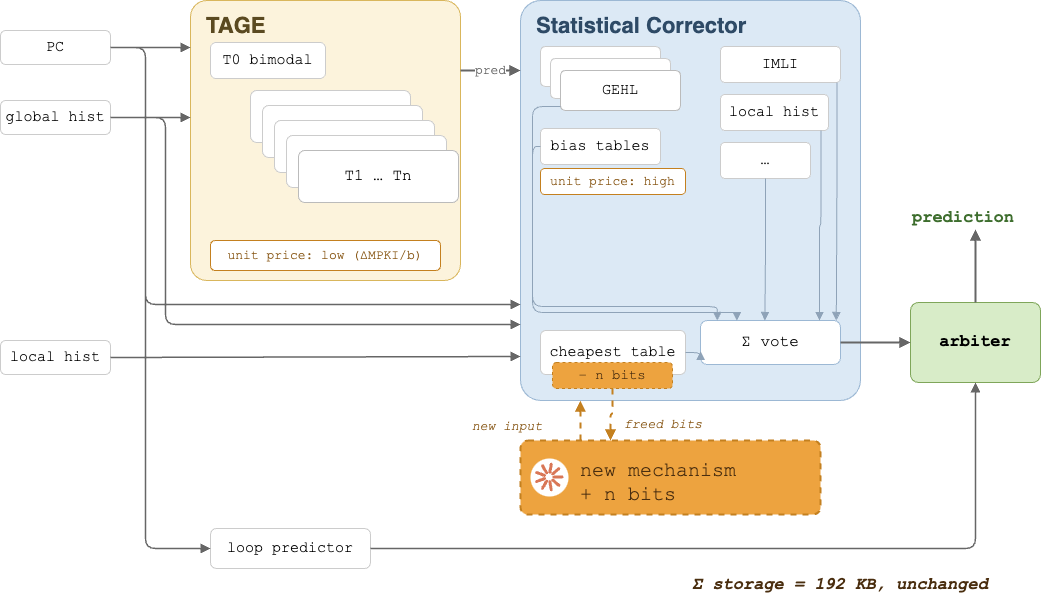}
  \caption{Resource exchange under a fixed storage budget. The existing TAGE and statistical-corrector structures expose residual errors and per-bit storage prices. A proposed mechanism receives reclaimed bits, while the total predictor storage remains 192~KB. The diagram is a conceptual overview of the search state, not a hardware block diagram.}
  \label{fig:architecture}
\end{figure}

We close the loop around the deployed predictor. First, we decompose residual mispredictions and measure, for every structure that can be independently shrunk or expanded, how much the MPKI changes per storage bit. An agent then proposes one modification. Search uses only 70 traces fixed in advance; the other 35 traces and the complete 105-trace set are reserved for deciding whether a candidate is accepted. Figure~\ref{fig:architecture} summarizes this resource-exchange view.

Starting from the shipped configuration of each of the nine submissions, the workflow produced a positive improvement that passed these rules. We subsequently measured the nine promoted changes, together with the official TAGE-SC-L reference host, on the 568 official evaluation traces. Those traces were not used in search or in any acceptance decision.

Our contributions are twofold. First, we describe a residual-misprediction-driven agent workflow that can be reused across branch predictors while preserving a fixed storage budget and an explicit acceptance contract. Second, using this workflow, we obtain a RUNLTS-derived predictor with 3.1864 MPKI on the public benchmark, currently the best-known branch predictor.

\section{Related work}

\subsection{CBP2025 predictors and automated search}

The nine CBP2025 submissions are our most direct comparators because they provide complete papers, source code, and a common competition evaluation environment. All use TAGE-SC-L as a principal structure but target different residual-error classes. RUNLTS feeds register-value summaries to a statistical corrector and combines arithmetic and geometric history lengths; it won the competition \citep{koizumi2025runlts}. The other submissions studied implementation-constrained TAGE-SC, load-value correlation, combinations of multiperspective perceptrons with TAGE, specialized predictors for hard branches, history-length and allocation policies, code-structure correlation, programming-idiom tracking, and value prediction along branch, arithmetic, and load dependency chains \citep{seznec2025tage,man2025lvcp,jimenez2016multiperspective,behrendt2025taming,caitage,mose2025pip,fan2025branch,koizumi2025runlts}.

The organizers reported results relative to an official 192~KB extended TAGE-SC-L baseline. Higher-ranked submissions improved on that reference, whereas lower-ranked submissions did not. Every submission used the 105 public training traces for design and tuning and reported its mean on that same set; none further divided the traces into a tuning set and a held-out acceptance set. The post-competition traces were then used to determine the final ranking \citep{koizumi2025runlts,seznec2025tage}. We therefore treat the shipped configurations as already tuned starting points, rather than retuning an unrelated baseline.

Automated search was already present in CBP2025. Cai et al. externalized table sizes and counter widths in TAGE-SC-L and used an evolutionary search, with heuristics to keep candidates near the storage limit \citep{caitage}. Jim\'enez first used a genetic algorithm to select features and transfer functions for a multiperspective perceptron, followed by local perturbation and hill climbing \citep{jimenez2016multiperspective}. Both studies searched and reported results on all 105 public traces. They did not report a pre-fixed acceptance rule or a trace subset kept out of tuning. When a candidate exceeded the budget, prior approaches compressed configurations using estimated sizes; they did not measure the misprediction price of removing each individual storage component. Our distinction is therefore not the use of automation itself, but what selects the next modification and which traces are allowed to decide whether it is accepted.

\subsection{Agent-driven hardware design}

A second line of work uses language models to generate candidates and an external evaluator to filter them. FunSearch and AlphaEvolve show that program search can discover mathematical constructions and algorithmic code even when the generator is imperfect, provided that evaluation is executable \citep{romera2024mathematical,novikov2025alphaevolve}. In computer architecture, Agentic Architect, AgentDSE, and gem5 Co-Pilot apply agents to cache replacement, branch prediction, prefetching, and simulator-parameter design-space exploration \citep{blasberg2026agentic,wang2026agentdse,fu2025gem5}. These systems automatically edit candidate designs, but the task, design space, and objective remain researcher-specified. Sun et al. split profiling, diagnosis, reduction, design, and integration across agents and feed uncovered prefetcher failures back into the next iteration; starting from the optimized Alecto prefetcher, they obtained a composite design that improved on unseen workloads \citep{sun2026prefetchers,li2025integrating}.

We adopt two principles from prior work: a generator may be imperfect when the evaluator is strong, and automated improvement should start from a tuned design. We differ by applying one workflow to all nine CBP2025 submissions and by making the responsibilities of the traces explicit: 70 traces support search, 35 traces support acceptance decisions, and the subsequently released evaluation traces support only the final measurement.

\subsection{Learning predictors and adaptive evaluation}

Machine-learning branch predictors form a complementary research route. The perceptron predictor of Jim\'enez and Lin is an important predecessor of statistical correction in TAGE-SC-L \citep{jimenez2001dynamic}. BranchNet uses a convolutional neural network for hard-to-predict branches, while branch runahead uses dependency-chain pre-execution to assist such branches \citep{zangeneh2020branchnet,pruett2021branch}. These approaches change the prediction model or execution mechanism and commonly use different storage budgets or interfaces from CBP. We instead keep the host interface and budget fixed and automatically improve conventional predictors.

The use of held-out data in adaptive search has also been studied methodologically. Repeatedly viewing the same holdout can weaken its testing value in adaptive analysis, motivating restricted access \citep{dwork2015reusable}. Updating a leaderboard only when a result strictly exceeds the current best can improve generalization in adaptive settings \citep{blum2015ladder}; preregistration work applies the same ``rules first, results later'' principle to evaluation procedures \citep{benz2021neurips}. These ideas are not contributions of this paper. We instantiate them for branch-predictor search: the acceptance rule is frozen before the 35-trace result is viewed, each candidate receives at most one acceptance evaluation, and that result is not used for further tuning.

This procedural separation is not a statistically independent test. A meta-analysis of machine-learning competitions found that repeated holdout use often overfits less than worst-case theory predicts, but the risk remains \citep{roelofs2019meta}. We therefore claim only a workflow-level separation of search and acceptance, not preservation of the full statistical validity of an untouched test set.

Finally, within the CBP2025 submissions and the literature surveyed here, we found no method that measures the effect of each storage adjustment on mispredictions and uses that measurement to choose the next structure to modify. Seznec noted that a small table can have little benefit and may mainly consume otherwise unused budget \citep{seznec2016tage}. Koizumi et al. similarly showed that a feature occupying too much storage can have negligible net contribution under a fixed budget \citep{koizumi2025runlts}. These observations make the opportunity cost of storage explicit, but they do not treat each storage component's price as a measured search signal. Our workflow starts from that signal.

\section{Method}

\subsection{Evaluation contract and data split}

Our agents are organized into a supervisor and workers. In our implementation, the supervisor injects prompts into worker sessions through a terminal multiplexer such as \texttt{herdr} and periodically monitors progress through Claude Code's \texttt{/loop} mechanism. Before each round, the supervisor writes a contract that fixes the evaluation metric and stopping conditions.

The primary metric is the number of conditional-branch mispredictions per kilo-instruction,
\begin{equation}
  \mathrm{MPKI}=1000\,\frac{N_{\mathrm{mispred}}}{N_{\mathrm{instr}}},
\end{equation}
measured in the steady-state latter half of each trace. Wrong-path cycles are a secondary metric. A candidate must fit the 192~KB storage budget, preserve the predictor interface, avoid trace-specific algorithms, and use only information available at prediction time. Each round evaluates at most 30 search candidates. If two consecutive rounds produce no promotion, the loop pauses for supervisor adjudication.

The 105 public training traces are fixed before search is started: 70 traces form the \emph{tuning70} search set and 35 form the \emph{held-out35} acceptance set. The tuning set supports diagnosis, tuning, and candidate filtering. The held-out set is accessed only for a promotion decision, at most once per candidate; its result cannot be used for later tuning, feature selection, or re-selection of the delivered configuration. The complete public set is called \emph{full105}. Because held-out35 is reused across candidates, it is an acceptance set rather than a statistically independent test set.

\subsection{Five-stage iteration}

\begin{figure*}[t]
  \centering
  \includegraphics[width=0.99\textwidth]{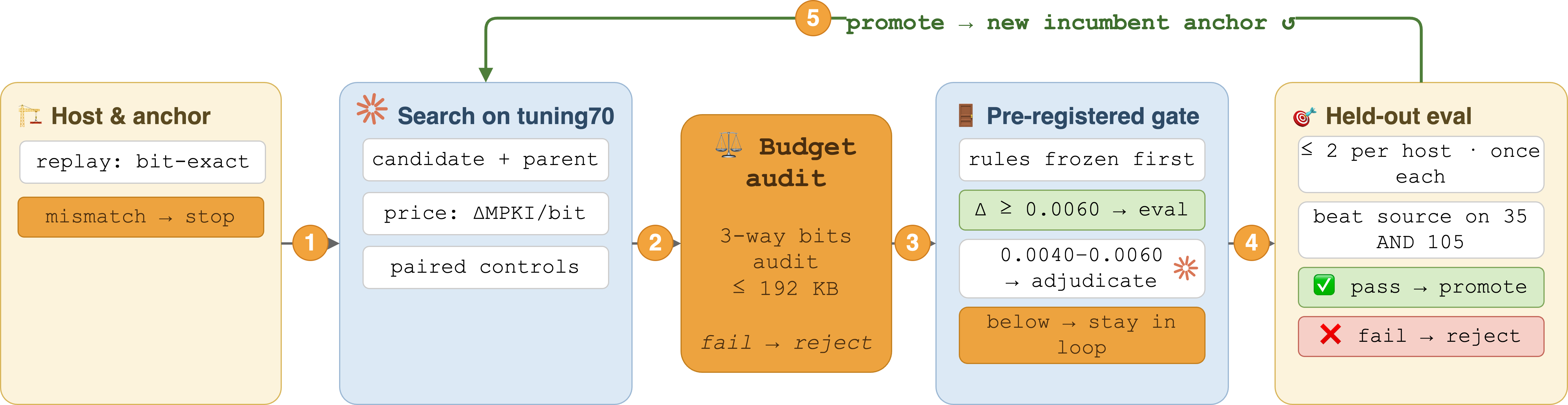}
  \caption{Agent iteration and evaluation gates. A bit-exact host replay establishes the incumbent anchor. Candidates are searched on tuning70 after paired controls, checked by a three-way budget audit, and admitted to a pre-registered gate. Only candidates that pass the frozen rule are evaluated on held-out35 and full105; a pass promotes the candidate and starts the next iteration.}
  \label{fig:agentflow}
\end{figure*}

Each iteration has five stages, shown in Figure~\ref{fig:agentflow}.

\begin{enumerate}
  \item \textbf{Measurement.} Decompose residual mispredictions, measure the coverage of candidate information, and estimate the storage cost of each independently shrinkable structure.
  \item \textbf{Search.} Rank modification directions from those measurements. A candidate enters tuning70 evaluation only after budget and causality checks.
  \item \textbf{Promotion.} Evaluate only candidates that meet the pre-registered threshold. A candidate first passes single-trace and trace-family dominance checks, then receives one held-out35 evaluation under the frozen rule.
  \item \textbf{Accounting.} Record every candidate, result, and decision reason, and re-check behavioral equivalence and storage accounting.
  \item \textbf{Supervision.} Decide whether to merge a candidate, update the incumbent anchor, and reset or increment the stopping counter before starting the next round.
\end{enumerate}

The measurement stage also assigns a storage price to each structure that can be shrunk or disabled. For a change that reclaims $\Delta b_i$ bits and increases MPKI by $\Delta m_i$ on tuning70, its unit price is
\begin{equation}
  \pi_i=\frac{\Delta m_i}{\Delta b_i}.
\end{equation}
The price supplies the budget for a new mechanism: low-price storage is reclaimed first, while the total remains fixed.

\subsection{Promotion rules and implementation audits}

The first two rounds used supervisor-approved promotion evaluations. After the loop became autonomous, a candidate had to improve on tuning70 by at least 0.010 MPKI relative to the current anchor. When the observed gain became concentrated in a single trace, we added dominance checks for individual traces and trace families. After migration to the winning RUNLTS host, the threshold was 0.0060 MPKI; gains between 0.0040 and 0.0060 MPKI required supervisor approval before the held-out result could be viewed. The final rule required strict improvement on both held-out35 and full105.

Rules could be tightened between completed rounds, but each candidate was judged by the version frozen before its held-out35 result was accessed. The held-out result therefore served only an acceptance decision and never a tuning signal.

Before entering the evaluation queue, every candidate passed three audits:
\begin{description}
  \item[Budget audit.] A hand-written storage inventory, the predictor's self-reported bit count, and a clean-directory rebuild had to agree and remain at or below 192~KB.
  \item[Behavior audit.] When a shared code path was modified, a build with the new feature disabled had to match the incumbent trace by trace; enabling the feature had to produce an observable behavioral or bit-count change.
  \item[Causality audit.] For every new input, the producing and reading callbacks were recorded to show that the information was available at prediction time, and all associated state was charged to the budget.
\end{description}

\subsection{External validation}

Only after all search was complete did we use the official post-competition set of 568 evaluation traces. These traces participated in no split, filter, promotion, or delivery decision, and their measurements were not fed back into the search.

\section{Results}

\subsection{Cross-host improvements}

\begin{figure*}[t]
  \centering
  \includegraphics[width=0.99\textwidth]{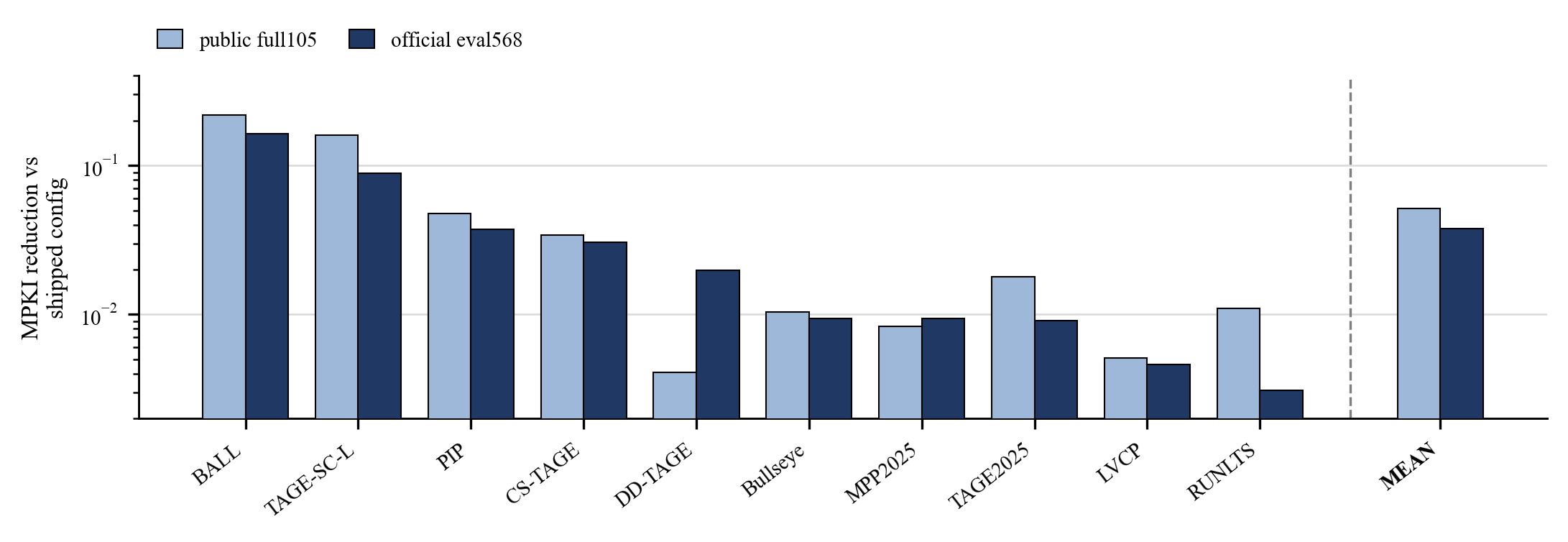}
  \caption{Generalization of promoted configurations. Bars show MPKI reduction relative to the shipped host on the public full105 set and on the official eval568 set. The mean is computed over the ten rows in Table~\ref{tab:hosts}; the logarithmic axis keeps the small gains visible.}
  \label{fig:hosts}
\end{figure*}

Table~\ref{tab:hosts} reports the MPKI reduction of each final configuration relative to its shipped configuration; positive values indicate fewer mispredictions. The official TAGE-SC-L row is the reference host, while the other nine rows are CBP2025 submissions. Figure~\ref{fig:hosts} visualizes the same comparison on a logarithmic scale.

\begin{table*}[t]
  \centering
  \caption{MPKI reduction relative to each shipped configuration. ``Public full105'' is the complete public training set; ``official eval568'' is the post-competition evaluation set. Positive values indicate improvement.}
  \label{tab:hosts}
  \small
  \begin{tabular}{@{}llrr@{}}
    \toprule
    Host & Main resource strategy & Public full105 & Official eval568 \\
    \midrule
    Official TAGE-SC-L & add a value-information path & 0.1597 & 0.0891 \\
    RUNLTS & add equality relations and adaptive weights & 0.0110 & 0.0031 \\
    TAGE2025 & enlarge the statistical corrector & 0.0179 & 0.0091 \\
    MPP2025 & adjust fusion weights by zero-bit count & 0.0083 & 0.0094 \\
    LVCP & adjust allocation by zero-bit count & 0.0051 & 0.0046 \\
    Bullseye & use idle budget for expansion & 0.0104 & 0.0094 \\
    DD-TAGE & shrink and reallocate storage & 0.0041 & 0.0198 \\
    CS-TAGE & move storage from the Bloom filter to the corrector & 0.0341 & 0.0305 \\
    PIP & shrink a negative-contribution weight table & 0.0474 & 0.0373 \\
    BALL & equal-budget internal reallocation & 0.2187 & 0.1634 \\
    \bottomrule
  \end{tabular}
\end{table*}

All ten hosts passed the pre-registered rules, and wrong-path cycles decreased in the same direction as MPKI. Improvements on held-out35 ranged from 0.0001 to 0.2503 MPKI. The held-out improvements for DD-TAGE and LVCP were below 0.001 MPKI, so their development results support only the direction of the effect. The positive values on official eval568 show that the promoted changes remained beneficial on the subsequently released traces.

\subsection{RUNLTS case study}

\begin{figure}[t]
  \centering
  \includegraphics[width=\columnwidth]{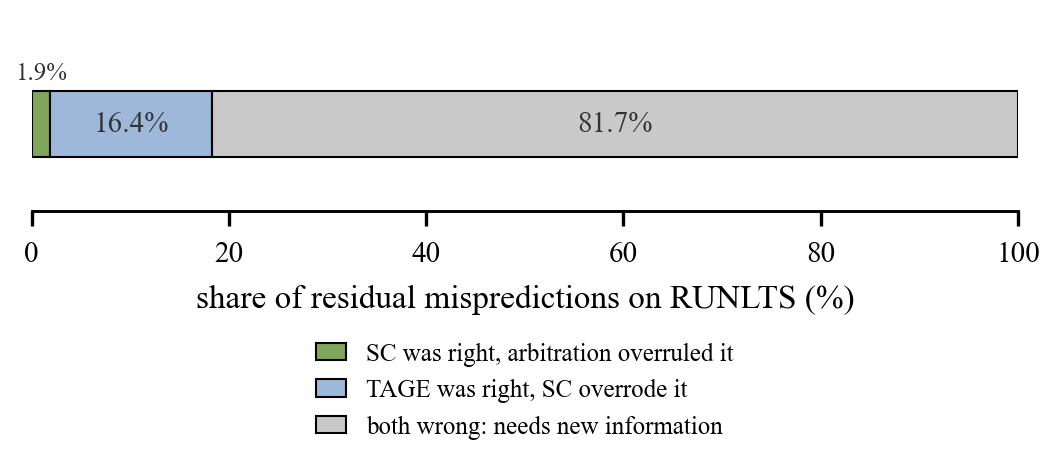}
  \caption{Decomposition of residual RUNLTS mispredictions. Most residuals were cases in which both existing predictors were wrong and therefore required new information.}
  \label{fig:decomposition}
\end{figure}

Deep search on the RUNLTS host started from 3.1975 MPKI on full105. Adding an equality-relation feature reduced MPKI to 3.1919; adding branch-address-specific adaptive weights then reduced it to 3.1864. The two changes used 2,028 bits in total, leaving 22 bits of the budget unused. Figure~\ref{fig:decomposition} shows why the first measurement did not simply call for a larger copy of an existing table: 81.7\% of residual errors were cases in which both TAGE and the statistical corrector were wrong, whereas 1.9\% and 16.4\% were arbitration errors in which one component was right.

\begin{figure}[t]
  \centering
  \includegraphics[width=\columnwidth]{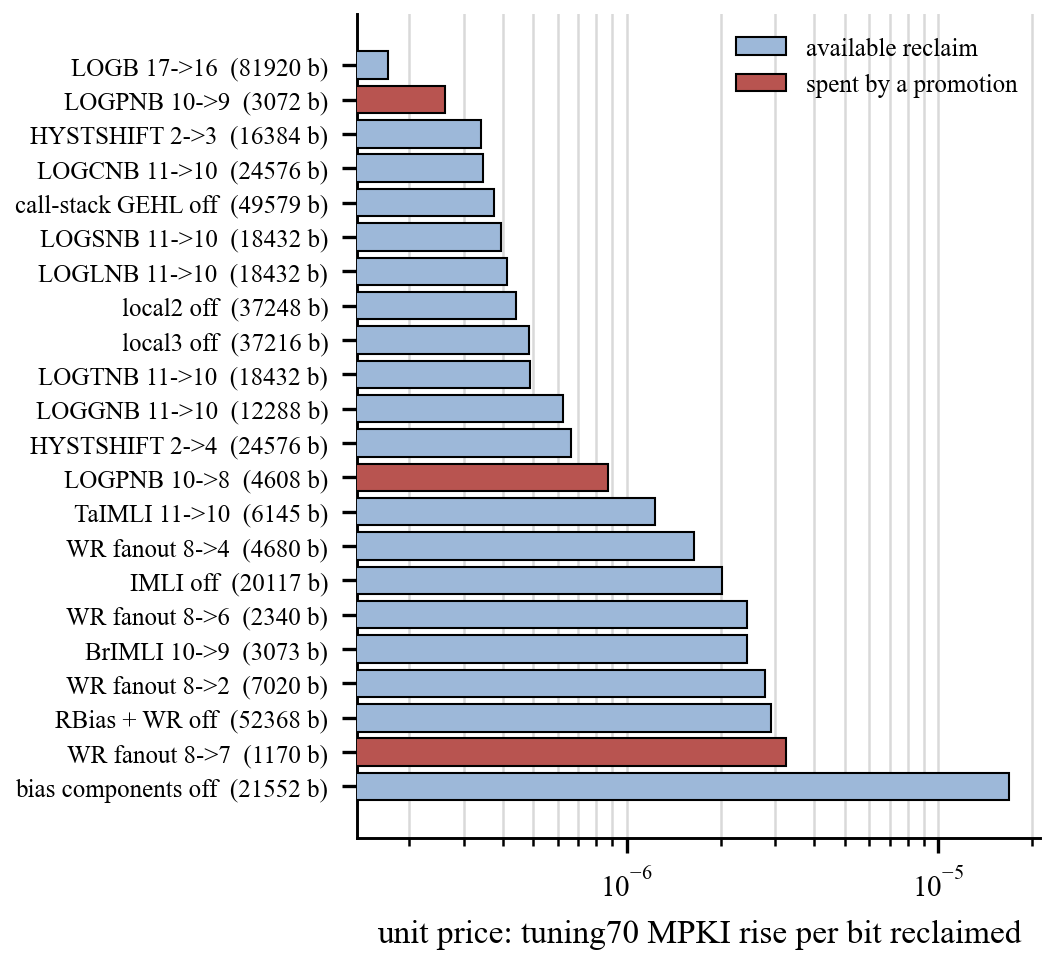}
  \caption{Measured storage prices on the RUNLTS host. Bars show the tuning70 MPKI increase per reclaimed bit; red bars identify reclaims spent by a promotion.}
  \label{fig:supply}
\end{figure}

The resulting storage menu is shown in Figure~\ref{fig:supply}. It ranks independently reclaimable structures by their tuning70 MPKI increase per reclaimed bit; the red entries are the reclaims actually used by a promoted configuration.

\begin{figure}[t]
  \centering
  \includegraphics[width=\columnwidth]{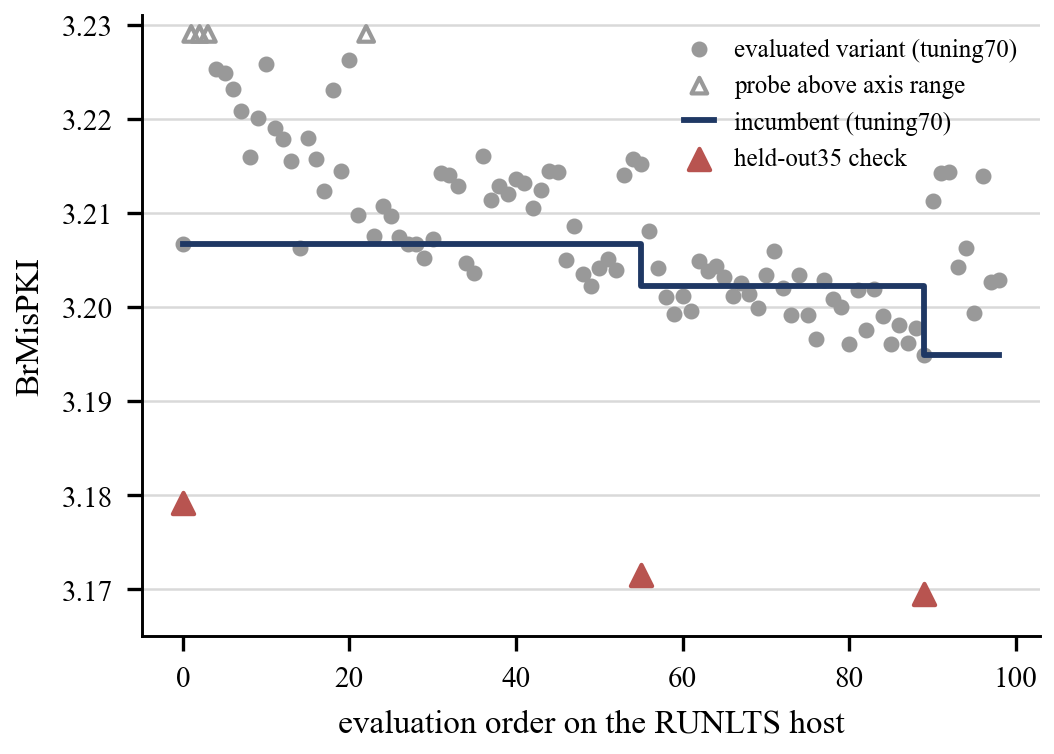}
  \caption{RUNLTS search trajectory on tuning70. Gray points are evaluated variants, the blue staircase is the incumbent, and red triangles are the held-out35 checks at promotion points. The held-out checks are deliberately separated from the dense search trajectory.}
  \label{fig:search}
\end{figure}

Evaluation discipline changed which candidates were accepted (Figure~\ref{fig:search}). One candidate reached a nominal 35.5\% improvement on tuning70, but 128\% of its net gain came from a single trace. Removing that trace reversed the direction, and held-out35 worsened by 0.0039 MPKI, so the candidate was rejected. A second candidate improved on tuning70 and full105 but worsened held-out35 by 0.0003 MPKI and was also rejected. The budget audit caught three bit-counting errors, and the behavior audit found three proposed features that had no observable effect.

\subsection{Storage strategy across hosts}

\begin{figure}[t]
  \centering
  \includegraphics[width=\columnwidth]{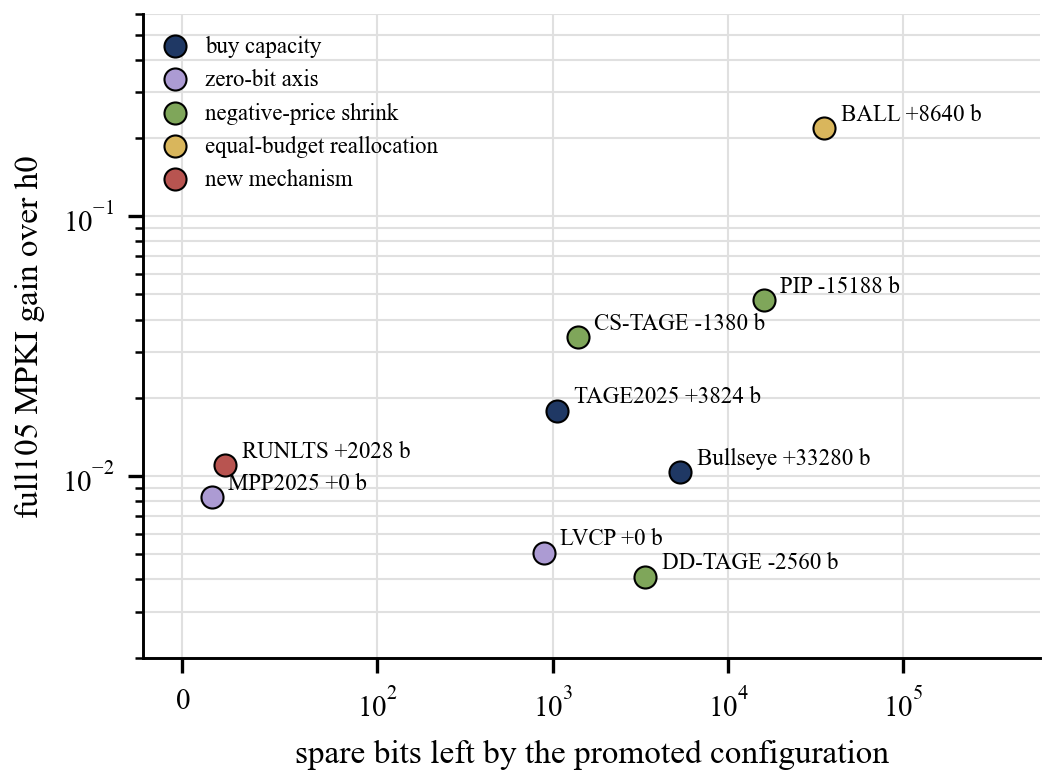}
  \caption{Promoted gain versus remaining storage. Each point is a host; color denotes the main resource strategy and the label gives the change in storage relative to the shipped configuration. Both axes are logarithmic away from zero.}
  \label{fig:budget}
\end{figure}

The promoted configurations used different ways to pay for new information (Figure~\ref{fig:budget}). Some bought capacity, some exploited zero-bit parameter axes, some removed structures with a negative measured price, and some performed equal-budget reallocation. The RUNLTS point is the only one labelled ``new mechanism'' because it adds information rather than only retuning an existing table. The variation across hosts supports using a measured residual and storage menu rather than imposing one global modification template.

\section{Discussion}

The central result is procedural. A predictor's residual errors can be turned into a ranked set of questions about missing information and storage opportunity cost. The supervisor--worker loop then lets agents explore those questions while keeping the acceptance decision outside the search feedback path. Applying the same protocol to nine already tuned submissions produced a passing improvement for every host, but the size of the effect depended strongly on the host and the way it could exchange storage.

The RUNLTS case also shows why an evaluator alone is insufficient. Search produced candidates that looked strong on the tuning set and even on full105, yet the frozen held-out check rejected them. Conversely, the accepted equality and adaptive-weight changes survived the official eval568 measurement. The frozen held-out check, not search-set progress, determined which candidates were promoted.

The broader implication is that similar agent-driven autoresearch is useful in domains with executable evaluation contracts. Early hand-specified search directions stalled; widening the agent's exploration space then produced the improvements reported here.

\section{Conclusion}

Under a fixed 192~KB budget, our workflow measured residual errors and per-bit storage prices, searched 70 traces, and froze each promotion rule before viewing held-out35. It improved all nine CBP2025 submissions; on RUNLTS, two changes reduced full105 MPKI from 3.1975 to 3.1864 using 2,028 bits, and the promoted configurations improved on eval568.

Residual-driven agent iteration therefore searches already-tuned predictors under an explicit evaluator, budget, and acceptance boundary. Using this workflow, we obtain the best-known branch predictor. Similar autoresearch can be applied in other domains that already have a strict evaluation contract.

\bibliographystyle{plainnat}
\bibliography{references}

@article{behrendt2025taming,
  title={Taming wild branches: Overcoming hard-to-predict branches using the bullseye predictor},
  author={Behrendt, Emet and Pun, Shing Wai and Nair, Prashant J},
  journal={arXiv preprint arXiv:2506.06773},
  year={2025}
}

@article{benz2021neurips,
  title={NeurIPS 2020 Workshop on Pre-Registration in Machine Learning},
  author={Benz, P and Zhang, C and Karjauv, A and Kweon, IS},
  year={2021},
  publisher={PMLR}
}

@article{blasberg2026agentic,
  title={Agentic Architect: An Agentic AI Framework for Architecture Design Exploration and Optimization},
  author={Blasberg, Alexander and Kypriotis, Vasilis and Skarlatos, Dimitrios},
  journal={arXiv preprint arXiv:2604.25083},
  year={2026}
}

@inproceedings{blum2015ladder,
  title={The ladder: A reliable leaderboard for machine learning competitions},
  author={Blum, Avrim and Hardt, Moritz},
  booktitle={International Conference on Machine Learning},
  pages={1006--1014},
  year={2015},
  organization={PMLR}
}

@article{caitage,
  title={TAGE-SC-L with a Code Structure Correlator},
  author={Cai, Lingzhe Chester and Deshmukh, Aniket and Lai, Evan and Mansoorshahi, Ali and Tatulescu, Mircea and Nudelman, Isaac and Patt, Yale N}
}

@article{dwork2015reusable,
  title={The reusable holdout: Preserving validity in adaptive data analysis},
  author={Dwork, Cynthia and Feldman, Vitaly and Hardt, Moritz and Pitassi, Toniann and Reingold, Omer and Roth, Aaron},
  journal={Science},
  volume={349},
  number={6248},
  pages={636--638},
  year={2015},
  publisher={American Association for the Advancement of Science}
}

@inproceedings{fan2025branch,
  title={Branch prediction via load value prediction: A case of ball (branchalu-load-load) predictor},
  author={Fan, Jun},
  booktitle={6th Championship Branch Prediction Workshop (in conjunction with ISCA 2025), Tokyo, Japan},
  year={2025}
}

@article{fu2025gem5,
  title={gem5 co-pilot: AI assistant agent for architectural design space exploration},
  author={Fu, Zuoming and Manley, Alex and Alian, Mohammad},
  journal={arXiv preprint arXiv:2510.19577},
  year={2025}
}

@inproceedings{jimenez2001dynamic,
  title={Dynamic branch prediction with perceptrons},
  author={Jim{\'e}nez, Daniel A and Lin, Calvin},
  booktitle={Proceedings HPCA Seventh International Symposium on High-Performance Computer Architecture},
  pages={197--206},
  year={2001},
  organization={IEEE}
}

@inproceedings{jimenez2016multiperspective,
  title={Multiperspective perceptron predictor},
  author={Jim{\'e}nez, Daniel A},
  booktitle={5th JILP Workshop on Computer Architecture Competitions (JWAC-5): Championship Branch Prediction (CBP-5)},
  year={2016}
}

@article{koizumi2025runlts,
  title={Runlts: Register-value-aware predictor utilizing nested large tables},
  author={Koizumi, Toru and Maekawa, Toshiki and Mizuno, Masanari and Kuroki, Maru and Tsumura, Tomoaki and Shioya, Ryota},
  journal={6th Championship Branch Prediction (CBP)},
  year={2025}
}

@inproceedings{li2025integrating,
  title={Integrating prefetcher selection with dynamic request allocation improves prefetching efficiency},
  author={Li, Mengming and Zhang, Qijun and Ren, Yongqing and Xie, Zhiyao},
  booktitle={2025 IEEE International Symposium on High Performance Computer Architecture (HPCA)},
  pages={204--216},
  year={2025},
  organization={IEEE}
}

@article{man2025lvcp,
  title={Lvcp: A load value correlated predictor for tage-sc-l},
  author={Man, Yang and Gou, Lingrui and Liu, Yuhang and Chen, Mingyu and Bao, Yungang},
  journal={6th Championship Branch Prediction (CBP)},
  year={2025}
}

@inproceedings{mose2025pip,
  title={PIP: An Ensemble of Programming-Idiom Predictors},
  author={Mose, Karl H and Chadwick, Alexandra W and Erd{\H{o}}s, M{\'a}rton and Nie, Jiayi and Antonova, Rika and Jones, Timothy M and Mullins, Robert D},
  booktitle={6th Championship Branch Prediction Workshop (in conjunction with ISCA 2025), Tokyo, Japan},
  year={2025}
}

@article{novikov2025alphaevolve,
  title={Alphaevolve: A coding agent for scientific and algorithmic discovery},
  author={Novikov, Alexander and V{\~u}, Ng{\^a}n and Eisenberger, Marvin and Dupont, Emilien and Huang, Po-Sen and Wagner, Adam Zsolt and Shirobokov, Sergey and Kozlovskii, Borislav and Ruiz, Francisco JR and Mehrabian, Abbas and others},
  journal={arXiv preprint arXiv:2506.13131},
  year={2025}
}

@inproceedings{pruett2021branch,
  title={Branch runahead: An alternative to branch prediction for impossible to predict branches},
  author={Pruett, Stephen and Patt, Yale},
  booktitle={MICRO-54: 54th Annual IEEE/ACM International Symposium on Microarchitecture},
  pages={804--815},
  year={2021}
}

@article{roelofs2019meta,
  title={A meta-analysis of overfitting in machine learning},
  author={Roelofs, Rebecca and Shankar, Vaishaal and Recht, Benjamin and Fridovich-Keil, Sara and Hardt, Moritz and Miller, John and Schmidt, Ludwig},
  journal={Advances in neural information processing systems},
  volume={32},
  year={2019}
}

@article{romera2024mathematical,
  title={Mathematical discoveries from program search with large language models},
  author={Romera-Paredes, Bernardino and Barekatain, Mohammadamin and Novikov, Alexander and Balog, Matej and Kumar, M Pawan and Dupont, Emilien and Ruiz, Francisco JR and Ellenberg, Jordan S and Wang, Pengming and Fawzi, Omar and others},
  journal={Nature},
  volume={625},
  number={7995},
  pages={468--475},
  year={2024},
  publisher={Nature Publishing Group UK London}
}

@inproceedings{seznec2016tage,
  title={Tage-sc-l branch predictors again},
  author={Seznec, Andr{\'e}},
  booktitle={5th JILP Workshop on Computer Architecture Competitions (JWAC-5): Championship Branch Prediction (CBP-5)},
  year={2016}
}

@article{seznec2025tage,
  title={Tage-sc for cbp2025},
  author={Seznec, Andr{\'e}},
  journal={6th Championship Branch Prediction (CBP)},
  year={2025}
}

@article{sun2026prefetchers,
  title={Why Do Prefetchers Fail? Let Agents Answer},
  author={Sun, Xiangfeng and Xu, Ceyu and Ai, Ningzhi and Zhu, Zeyu and Yuan, Yiyang and Xie, Yuan},
  journal={arXiv preprint arXiv:2608.13027},
  year={2026}
}

@article{wang2026agentdse,
  title={AgentDSE: Reasoning-Augmented Architectural Design Space Exploration},
  author={Wang, Chenyu and Shi, Jiahe Caroline and Kong, David and Boning, Duane S and Wan, Zishen and Du, Yilun and Reddi, Vijay Janapa},
  journal={arXiv preprint arXiv:2606.21836},
  year={2026}
}

@inproceedings{zangeneh2020branchnet,
  title={Branchnet: A convolutional neural network to predict hard-to-predict branches},
  author={Zangeneh, Siavash and Pruett, Stephen and Lym, Sangkug and Patt, Yale N},
  booktitle={2020 53rd Annual IEEE/ACM International Symposium on Microarchitecture (MICRO)},
  pages={118--130},
  year={2020},
  organization={IEEE}
}

\end{document}